\documentclass[runningheads,letterpaper,orivec]{llncs}
\usepackage[T1]{fontenc}
\usepackage[utf8]{inputenc}
\usepackage{microtype}
\usepackage{graphicx}
\usepackage{booktabs}
\usepackage{array,tabularx}
\usepackage{amsmath,amssymb}
\usepackage{url}
\usepackage{xurl}
\usepackage[hidelinks]{hyperref}
\usepackage{orcidlink}
\usepackage[section]{placeins}
\usepackage{flafter}
\hypersetup{pdftitle={Eye-Tracking Quality in Retail Marketing Reports: Product Rankings and EEG Evidence},pdfauthor={Liang Zhao and Pablo Rivas}}
\title{Eye-Tracking Quality in Retail Marketing\texorpdfstring{\\}{ }Reports: Product Rankings and EEG Evidence}
\titlerunning{Eye-Tracking Quality in Retail Marketing Reports}
\author{
Liang~Zhao\inst{1}\orcidlink{0000-0002-5478-6489}
\thanks{Correspondence: \email{zhaoliang@sau.edu}, \email{pablo.rivas@marist.edu}.}
\and
Pablo~Rivas\inst{2}\orcidlink{0000-0002-8690-0987}\protect\footnotemark[1]
}
\authorrunning{L. Zhao and P. Rivas}
\institute{
Department of Marketing, St. Ambrose University,\\
Davenport, IA 52803, USA\\
\email{zhaoliang@sau.edu}
\and
Department of Computing Technology, Marist University,\\
Poughkeepsie, NY 12601, USA\\
\email{pablo.rivas@marist.edu}
}

\begin{document}
\maketitle
\begin{abstract}
Eye tracking and electroencephalography (EEG) link consumer attention and brain activity to retail products. Gaze drives rankings and EEG assignment, yet their joint sensitivity to gaze quality remains unclear. Here we show that controlled gaze changes alter rankings and reduce reportable EEG evidence. Using NeuMa recordings from 42 participants across six brochure pages, we evaluate 73 conditions with fixed EEG features. At 20\% gaze loss, 36.67\% of evaluated top-three lists change, mean EEG support retention falls to 67.87\%, and absolute relative-alpha drift averages 0.39 percentage points on shared support. These findings motivate joint reporting of ranking uncertainty and EEG support.
\keywords{Eye tracking \and EEG \and Marketing research \and Data quality \and \mbox{Responsible AI}}
\end{abstract}

\section{Introduction}
\label{sec:introduction}

Eye tracking and electroencephalography (EEG) provide complementary evidence for understanding how consumers interact with retail environments. Eye tracking reveals where consumers direct their visual attention, while EEG captures changes in brain activity during viewing. Together, these modalities offer marketing researchers valuable tools for comparing products, evaluating visual layouts, and designing consumer studies. The scientific and practical value of these measurements depends on the reliability of the methods used to translate biometric recordings into meaningful product-level evidence~\cite{R20Plassmann2015}.

Recent research has examined consumer choice and the information that neural measurements contribute alongside visual attention~\cite{R09Kalaganis2025,R13Usman2025,R08Bulut2026}. The NeuMa dataset provides synchronized eye-tracking and EEG recordings for investigating these relationships in a retail setting~\cite{R01Georgiadis2023}. Within this type of analysis, gaze serves two essential functions: it determines the distribution of observed attention across products and provides the temporal basis for assigning EEG measurements to individual products.

This shared dependence raises an important methodological question: how does gaze quality affect the stability of product rankings and the availability of product-linked EEG evidence? Spatial offsets can redistribute viewing time across product boundaries, while missing gaze data can reduce the evidence available for individual summaries. These effects become particularly important when products receive similar amounts of attention or when EEG reporting requires a minimum amount of valid viewing time. Assessing these two outcomes together provides a more complete understanding of biometric reporting reliability.

Here, we address this question through a controlled secondary analysis of NeuMa recordings from 42 participants viewing six retail brochure pages. Our experimental framework evaluates 73 conditions, including spatial offsets and missing-time scenarios, while preserving product regions, reference eligibility, and EEG window features. Paired participant resampling quantifies uncertainty while maintaining the relationship between modalities. This allows us to trace changes in product rankings and EEG summaries directly to changes in gaze information.

Our results reveal substantial sensitivity in both reporting outcomes. At 20\% missing gaze time, 36.67\% of evaluated top-three lists changed, yielding 12.22\% mean membership turnover. Mean participant-weighted retention of reference EEG summaries fell to 67.87\%, while mean absolute assignment change on shared support was 0.39 percentage points of relative alpha. These findings establish the importance of evaluating numerical stability and evidence retention and motivate a joint reporting framework for biometric marketing research and multimodal AI.

The remainder of this paper is organized as follows. Section~\ref{sec:related} reviews prior work on gaze quality, attention measurement, and EEG-based retail analysis. Section~\ref{sec:methods} describes the dataset, experimental design, evaluation metrics, and statistical methods. Section~\ref{sec:results} presents the experimental findings on product ranking sensitivity and EEG evidence retention. Section~\ref{sec:discussion} discusses their implications for biometric marketing research and multimodal AI, along with practical reporting recommendations and study limitations. Finally, Section~\ref{sec:conclusion} summarizes the main contributions and conclusions.

\section{Related Work}
\label{sec:related}

\subsection{Gaze quality and attention reports}

The interpretation of visual attention begins with assigning recorded gaze to meaningful regions of a stimulus. In marketing research, these areas of interest (AOIs) often correspond to products, prices, brand elements, or promotional messages. Orquin et al.~\cite{R02Orquin2016} frame this assignment as a signal detection problem, showing how spatial measurement error and object proximity affect the accuracy of fixation classification. Complementary evidence from Hessels et al.~\cite{R03Hessels2016} demonstrates that region geometry influences the sensitivity of attention measures to gaze noise. Together, these studies establish the importance of considering measurement quality when defining and interpreting AOIs. Recent work extends this perspective through systematic approaches to region design and the assessment of spatial accuracy, precision, and data loss~\cite{R04Hooge2026,R05Niehorster2026}.

For marketing researchers, these measurement concerns have practical consequences when attention estimates are translated into ranked product lists. In their study of advertising attention, Yfantidou et al.~\cite{R06Yfantidou2025} emphasize the value of testing the sensitivity of reported attention measures to analytical choices. Retail reports present a particularly useful setting for such evaluations because products with similar attention shares may exchange positions following small changes in gaze assignment. Consequently, the stability of a ranked list depends on both measurement quality and the separation between competing products near the ranking cutoff. This relationship motivates evaluating ranked membership alongside changes in the full attention distribution. Explicit reporting of measurement uncertainty, processing choices, and data loss further supports the interpretation and reproducibility of these outcomes~\cite{R12Dunn2024}.

\subsection{Gaze-linked EEG in retail analysis}

The availability of synchronized eye-tracking and EEG recordings has expanded opportunities for studying consumer behavior through multimodal analysis. The NeuMa dataset provides a common experimental setting for examining these relationships during retail browsing~\cite{R01Georgiadis2023}. Studies have combined EEG connectivity features with eye movement patterns and applied multimodal learning methods to consumer-choice prediction~\cite{R09Kalaganis2025,R13Usman2025}. These approaches illustrate how behavioral and neural measurements can inform computational models of consumer decisions.

Recent research has placed greater emphasis on understanding the information captured by such models. Priyadharshini and Shridevi~\cite{R07Priyadharshini2026} examine engagement decoding in relation to label construction and information leakage, while Bulut et al.~\cite{R08Bulut2026} investigate the predictive contribution of EEG under controls for viewing duration and revisits. Their findings draw attention to the role of viewing behavior in constructing and interpreting product-linked EEG features. This concern also connects with established research on overlapping neural responses during free viewing and the influence of ocular activity on EEG measurements~\cite{R14Dimigen2021,R15Ploechl2012}.

Our study brings these methodological perspectives together through a controlled evaluation of multimodal reporting reliability. Whereas previous research has examined region assignment, attention measurement, and consumer prediction, we investigate how changes in gaze quality propagate through two connected reporting outcomes: product rankings and gaze-linked EEG summaries. By preserving EEG window features and varying their gaze-based product assignments, we quantify changes in descriptive relative-alpha values alongside the availability of supporting evidence. This joint evaluation connects established biometric measurement principles with practical marketing reports and the assessment of multimodal inputs used in AI applications.

\section{Study Design and Methods}
\label{sec:methods}
\subsection{Data, fixed sample, and time representation}
\paragraph{Source equipment and consumer task.}
The NeuMa team recorded eye tracking with a Tobii Pro Fusion at 120~Hz and EEG with a Wearable Sensing DSI-24 at 300~Hz. Participants viewed six supermarket brochure pages, each with 24 product regions, and clicked products they intended to buy. The source team conducted data collection, eye-tracker calibration, and EEG cleaning~\cite{R01Georgiadis2023}. The released EEG contains 19 scalp channels; our analysis uses O1, O2, and Pz.

\begin{figure}[h!]
\centering
\includegraphics[width=\linewidth]{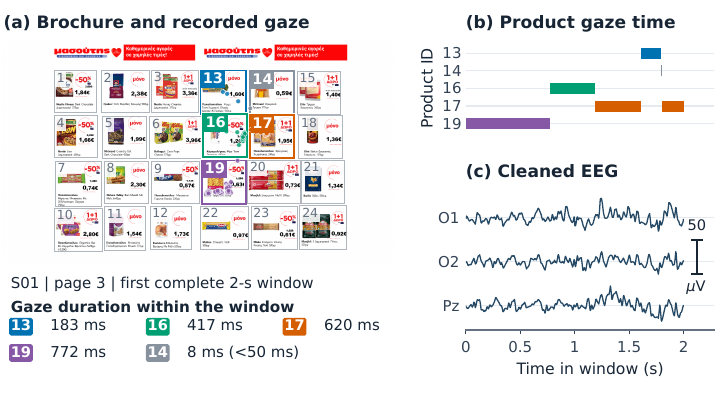}
\caption{Recorded NeuMa data for participant S01 on brochure
page 3~\cite{R01Georgiadis2023}. All panels cover the first complete
2-s window of this page's first visit, 0.894--2.894~s after onset.
(a) Released brochure and product regions with fused gaze locations.
(b) The 241 clipped viewing intervals; colors match panel (a).
(c) Released cleaned EEG from O1, O2, and Pz (600 samples per channel),
vertically offset with a 50~$\mu$V scale bar; panels (b,c) share time.
Four product durations meet the 50-ms threshold for weighting the
fixed relative-alpha value; product 14's 8-ms interval appears in gray.}
\label{fig:recorded-data}
\end{figure}

Figure~\ref{fig:recorded-data} shows how a recorded viewing interval
links the study's inputs. Gaze locations identify product viewing in
panel (a); panels (b,c) align product assignments and cleaned EEG.
The same viewing time supplies attention shares and weights fixed
EEG window values for product summaries.

We used version 4 raw gaze and corresponding continuous cleaned EEG, checking file identity, channel labels, synchronized timestamps, and released alignment endpoints. In the two pilot XDF files, gaze headers listed 600~Hz, while synchronized timestamps indicated about 120~Hz, consistent with the released eye-tracking structure. Viewing time followed the timestamp-based interval rules below. We fixed the protocol after that pilot and before inspecting full stress outcomes. All 42 paired recordings completed reference processing.

Gaze coverage is the fraction of elapsed page-viewing time represented by computable gaze intervals. A participant--page record required at least 5~s elapsed viewing time and at least 70\% reference coverage. Each main page required at least 20 eligible participants. All six pages passed, yielding 247 of 252 records. S10 contributed on page 2; that participant's other five pages fell below the coverage threshold. Table~\ref{tab:sample} gives the fixed counts. All 42 participants had at least one supported reference EEG product. Page 4 had the smallest EEG set: 31 participants and 145 entries.

\begin{table}[h!]
\centering
\caption{Fixed reference sample by brochure page. EEG entries represent
supported participant--page--product records. Participants may
contribute to multiple pages.}
\label{tab:sample}
\small
\renewcommand{\arraystretch}{1.15}
\begin{tabular*}{0.9\linewidth}{@{\extracolsep{\fill}}crrr@{}}
\toprule
& \multicolumn{2}{c}{\textbf{Participants}} & \\
\cmidrule(lr){2-3}
\textbf{Page} & \textbf{Gaze} & \textbf{EEG support}
              & \textbf{EEG entries} \\
\midrule
1 & 41 & 41 & 363 \\
2 & 42 & 41 & 244 \\
3 & 41 & 36 & 244 \\
4 & 41 & 31 & 145 \\
5 & 41 & 40 & 303 \\
6 & 41 & 38 & 189 \\
\bottomrule
\end{tabular*}
\end{table}

For each sample, we averaged coordinates from two usable eyes or retained the single usable eye. Usable coordinates were finite and within the closed unit interval. Coordinates mapped to actual page dimensions and the 24 released rectangular product regions. Half-open boundaries gave exclusive labels; points in overlaps or outside every product were unassigned. Unassigned time remained in the attention denominator.

Each sample represented a forward interval clipped to its page visit and capped at 1.5 times the median positive original sampling interval. Repeated visits kept their order and boundaries. These intervals preserved gaps, visit ends, and elapsed time while allowing exact block subtraction. Dwell and unassigned time summed to retained computable time in every condition.

\subsection{Controlled spatial offsets and missing time}
The experiment contained 73 conditions: the reference, 12 spatial offsets, and 60 missing-time settings. Spatial shifts translated the fused gaze point left, right, up, or down by 0.25\%, 0.50\%, or 1.00\% of the relevant image axis. Horizontal shifts used width and vertical shifts used height. Each setting applied the same direction and fraction across participants and visits. Sample time weights and the reference computable mask stayed fixed; shifted off-image points entered the unassigned category. The axis-based definition also fixes the physical scale of each direction: on the 3,000-by-1,688-pixel source images, a 1\% shift is 30 horizontal or 16.88 vertical pixels.

Missing-time conditions removed 5\%, 10\%, or 20\% of reference computable gaze time per visit, including unassigned time. A 250-ms grid began at each visit start, with one random block order per participant, visit, and draw. Each level used twenty draws. Removal sets were nested; a partial final block supplied the exact target time. Selection depended on time and random order. Spatial and missing-time families were evaluated separately, retaining each planned direction or draw in its family summary.

\subsection{Attention shares and ranked membership}
An attention share expresses a product's viewing time as a fraction of retained computable gaze time. Let $d_{spkc}$ be retained time for participant $s$, page $p$, category $k$, and condition $c$, with $k=0$ denoting unassigned time. The participant profile and equal-participant group share are
\begin{equation}
q_{spkc}=\frac{d_{spkc}}{\sum_{j=0}^{24}d_{spjc}},\qquad
Q_{pkc}=\frac{1}{|\mathcal S_p|}\sum_{s\in\mathcal S_p}q_{spkc},
\label{eq:shares}
\end{equation}
where $\mathcal S_p$ is the fixed eligible sample for page $p$. Repeat visits were combined before forming the profile. We ranked the 24 products by unrounded $Q_{pkc}$, breaking exact ties by ascending product ID. A ranked set required at least three strictly positive product shares.

Top-three turnover measures the fraction of listed members replaced. For reference set $T_{p0}$ and changed set $T_{pc}$, it is
\begin{equation}
U_{pc}=1-\frac{|T_{p0}\cap T_{pc}|}{3}.
\label{eq:turnover}
\end{equation}
We averaged it equally across the six fixed pages and then across the four directions or 20 loss draws. Each condition's group ranking was calculated before averaging its turnover. All required pages and planned conditions had to be defined for a family mean.

Total variation (TV) measures how much the complete attention profile changes within a participant:
\begin{equation}
V_{spc}=\frac12\sum_{k=0}^{24}|q_{spkc}-q_{spk0}|.
\label{eq:tv}
\end{equation}
We averaged TV over eligible pages and planned conditions within participant, then equally across participants. It measures change in participant profiles; turnover uses group-ranked sets. Supporting diagnostics included gaze coverage, unassigned share, reference cutoff gaps, and bootstrap membership frequencies.

\subsection{Fixed EEG features and product support}
Relative alpha is the share of signal power in the 8--13~Hz range relative to power in the stated 4--30~Hz range. We used the mean of this ratio across the prespecified O1, O2, and Pz channels. This transparent ratio and fixed three-channel average make each product summary traceable to its window values and gaze weights.

We calculate an EEG value for each time window. Gaze weights its contribution to each product. Changing gaze while keeping window values fixed measures change in the product's weighted signal summary.

Two-second windows advanced by one second on a fixed continuous grid: 600 samples per window and a 300-sample step at 300~Hz. Complete windows were retained within page visits. A constant-detrended, periodic-Hann periodogram used a one-sided density spectrum and an FFT length equal to the window length. Trapezoidal integration over inclusive frequency bins gave
\begin{equation}
F_{sw}=\frac{100}{3}\sum_{e\in\{\mathrm{O1,O2,Pz}\}}
\frac{P_{swe}(8\text{--}13\,\mathrm{Hz})}{P_{swe}(4\text{--}30\,\mathrm{Hz})}.
\label{eq:alpha}
\end{equation}
All three channels required finite samples and positive denominator power. The feature table and its window-quality mask stayed fixed throughout the experiment.

A window contributes in proportion to the retained time spent viewing the product within it. Let $a_{spkwc}$ be that time for window $w$, with contributions below 50~ms set to zero. The product's weighted EEG summary was
\begin{equation}
E_{spkc}=\frac{\sum_w a_{spkwc}F_{sw}}{\sum_w a_{spkwc}}.
\label{eq:assigned}
\end{equation}
A product required at least 2~s of unique supported gaze time and three contributing finite windows. We computed unique time from interval unions across qualifying windows and applied these fixed rules throughout the stress grid.

Retention measures the fraction of reference products that still meet these support rules. Assignment change, also called drift, measures the mean absolute difference among products supported in both conditions. For reference set $\mathcal K^0_{sp}$ and its retained subset $\mathcal K^c_{sp}$, we calculated
\begin{equation}
R_{spc}=\frac{|\mathcal K^c_{sp}|}{|\mathcal K^0_{sp}|},\qquad
D_{spc}=\frac{1}{|\mathcal K^c_{sp}|}\sum_{k\in\mathcal K^c_{sp}}
|E_{spkc}-E_{spk0}|.
\label{eq:eegoutcomes}
\end{equation}
Retention $R$ retains the fixed reference denominator; drift $D$ is in percentage points of relative alpha. An empty retained subset gives zero retention and unavailable drift. An empty reference set gives unavailable EEG outcomes. Newly supported products were recorded separately.

Drift was averaged over shared products, then defined pages and conditions within participant, then participants. Retention followed the same page, condition, and participant hierarchy, preserving zero retention where all reference products lost support. A separately labeled pooled retained-entry ratio provided a count-based summary. Window mixing was recorded through the number of qualifying products and the largest-product fraction of retained computable window time.

\subsection{Participant uncertainty and verification}
We drew 2,000 bootstrap samples of 42 participants with replacement. Each selected participant's linked records remained together across pages and conditions, with multiplicities preserved. Reference and changed group shares and top-three sets were recomputed in every resample. Eligibility and the six pages stayed fixed. We used 95\% percentile intervals with linear quantiles and recorded the number of defined estimates. Direction and loss-draw spread was reported separately from participant uncertainty. PCG64 random streams used separate namespaces for missing-time masks and resampling, with base seed 20261206.

A reference-only eye-choice check compared left-eye, right-eye, and fused processing on the same eligible participant subset with positive time in both eyes. Its turnover used the matched group lists and its TV used within-person profile differences. This was a descriptive processing comparison.

Signal checks covered recorded gaze--EEG clock alignment, channel identity, cleaned length, and released alignment endpoints. We checked coordinate usability and exclusive product-region assignment before aggregation. Assigned and unassigned time had to sum to computable viewing time while preserving gaps and visit boundaries. Further checks covered exact loss targets, nested removal, fixed EEG values, and participant averaging. Independent recalculation reproduced participant outcomes, group rankings, and all 720 condition/scenario interval rows, each with 2,000 defined estimates.

\section{Results}
\label{sec:results}
\subsection{Attention change across the stress grid}
\begin{figure}[h!]
\centering
\includegraphics[width=\linewidth]{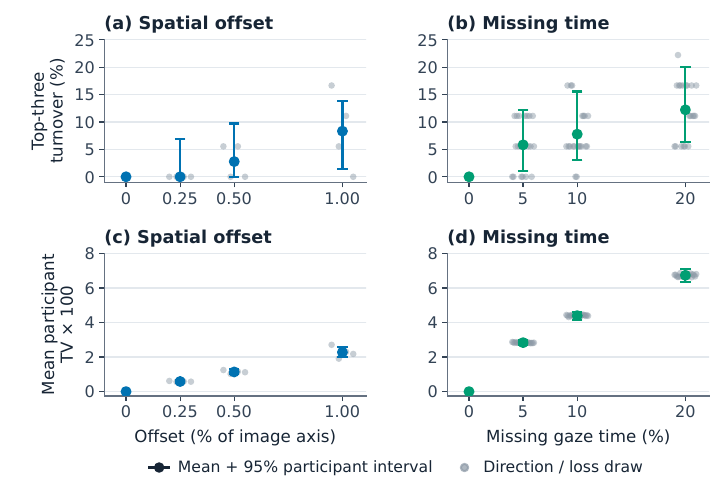}
\caption{Attention-report sensitivity across the fixed six pages. Panels (a,b) give top-three membership turnover from equal-participant group rankings; panels (c,d) give mean participant-level total variation (TV) across 25 attention categories, including unassigned time. Main points average four spatial directions or 20 loss draws. Whiskers show 95\% paired participant percentile intervals from 2,000 resamples. Gray points show direction-specific or loss-draw-specific estimates, with small horizontal offsets for visibility. Offsets use the relevant image axis; missing time is a fraction of reference computable gaze time.}
\label{fig:attention}
\end{figure}

Figure~\ref{fig:attention} presents the two attention outcomes together, while Table~\ref{tab:attention} gives their estimates and participant intervals. Mean participant TV increased from 0.59 to 2.28 on the $\times100$ scale across the three offset sizes. Top-three turnover was 0.00\%, 2.78\%, and 8.33\%. At the 0.25\% setting, the full-sample lists retained their reference membership, with an interval extending to 6.94\%. At 1\%, six of the 24 page-by-direction lists each replaced one product. This gives 25\% of lists with a change and a mean replaced-member fraction of 8.33\%.

\begin{table}[h!]
\centering
\caption{Sensitivity of attention reports to spatial offsets and gaze
time loss. Intervals are 95\% paired participant percentile intervals.
Turnover measures changes in group top-three membership; total
variation (TV) measures mean within-participant attention profile
change across 25 categories.}
\label{tab:attention}
\small
\renewcommand{\arraystretch}{1.15}
\begin{tabular*}{\linewidth}{@{\extracolsep{\fill}}lrrcrc@{}}
\toprule
& & \multicolumn{2}{c}{\textbf{Turnover (\%)}}
  & \multicolumn{2}{c}{\textbf{Mean TV} $\boldsymbol{\times 100}$} \\
\cmidrule(lr){3-4}
\cmidrule(lr){5-6}
\textbf{Setting} & \textbf{Level}
& \textbf{Estimate} & \textbf{95\% CI}
& \textbf{Estimate} & \textbf{95\% CI} \\
\midrule
Spatial offset & 0.25\% & 0.00 & [0.00, 6.94]
                        & 0.59 & [0.52, 0.67] \\
               & 0.50\% & 2.78 & [0.00, 9.72]
                        & 1.14 & [1.00, 1.30] \\
               & 1.00\% & 8.33 & [1.39, 13.89]
                        & 2.28 & [2.02, 2.59] \\
\addlinespace
Time loss      &  5\%   & 5.83 & [1.11, 12.22]
                        & 2.84 & [2.71, 2.96] \\
               & 10\%   & 7.78 & [3.06, 15.56]
                        & 4.40 & [4.17, 4.63] \\
               & 20\%   & 12.22 & [6.39, 20.00]
                        & 6.74  & [6.35, 7.11] \\
\bottomrule
\end{tabular*}
\end{table}

Under 5\%, 10\%, and 20\% missing time, mean participant TV reached 2.84, 4.40, and 6.74 on the $\times100$ scale. Mean turnover reached 5.83\%, 7.78\%, and 12.22\%. Descriptive counts from the saved lists show 21, 28, and 44 changed lists among the 120 page-by-draw lists at those levels, each with one member replaced. At 20\% loss, 44 of 120 lists changed (36.67\%), each replacing one of three members; the mean replaced-member fraction is therefore 12.22\%. These 120 lists are repeated evaluations of six pages across 20 draws within the fixed 42-participant design.

The gray points in Fig.~\ref{fig:attention} show variation across directions and loss draws. At the 1\% offset, mean turnover was 16.67\% left, 5.56\% right, 11.11\% up, and 0.00\% down. The planned average summarizes these specified directions, while their individual values show how the layouts and axis-based shifts affect membership.

\subsection{Page effects and the reference cutoff}
\begin{figure}[h!]
\centering
\includegraphics[width=\linewidth]{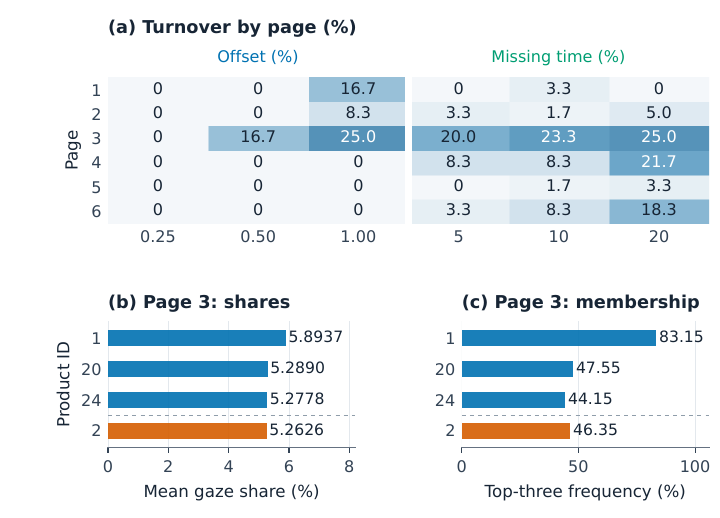}
\caption{Page effects and the reference ranking boundary. (a) Mean top-three turnover by fixed page and setting, averaged over four directions or 20 loss draws; cells give point estimates. (b) Page 3's four largest reference shares, with a third--fourth gap of 0.01515 percentage points. (c) Their top-three membership frequencies across 2,000 participant resamples. Blue bars mark the full-sample top three, orange the fourth product, and the dashed line the cutoff. Membership frequency measures resampled list inclusion. All panels use the main fixed sample; (b,c) show its page 3 reference.}
\label{fig:rank-context}
\end{figure}

Figure~\ref{fig:rank-context} links the page results to the reference ranking boundary. Panel~(a) shows that page 3 had the greatest, or tied greatest, turnover in every nonzero main scenario. It accounted for the membership changes at 0.50\% offset and reached 25.00\% turnover at both 1\% offset and 20\% time loss. At the latter setting, pages 4 and 6 also reached 21.67\% and 18.33\%. Page effects varied across loss levels: page 1 gave 0\%, 3.33\%, and 0\% at 5\%, 10\%, and 20\% loss.

Figure~\ref{fig:rank-context}(b) gives the four largest reference shares on page 3. Product 24, ranked third, had 5.2778\%; product 2, ranked fourth, had 5.2626\%. Their gap was 0.01515 percentage points. All six pages had third-versus-fourth gaps below 0.20 percentage points. These close boundaries provide context for the response of a discrete list to small share changes.

Figure~\ref{fig:rank-context}(c) shows participant-resampling uncertainty at that boundary. Product 24 appeared in 44.15\% of page 3's reference bootstrap top-three sets, while product 2 appeared in 46.35\%. Across all pages, the original third-ranked product appeared in 37.75--47.60\% of reference resampled sets. Some leading products were more stable: page 1 product 6 appeared in 99.75\%. Membership frequency thus supplies useful information alongside the full-sample ordering. The paired perturbation analysis compares reference and changed lists within each resampled group of participants.

\subsection{EEG assignment change and retained evidence}
\begin{figure}[h!]
\centering
\includegraphics[width=\linewidth]{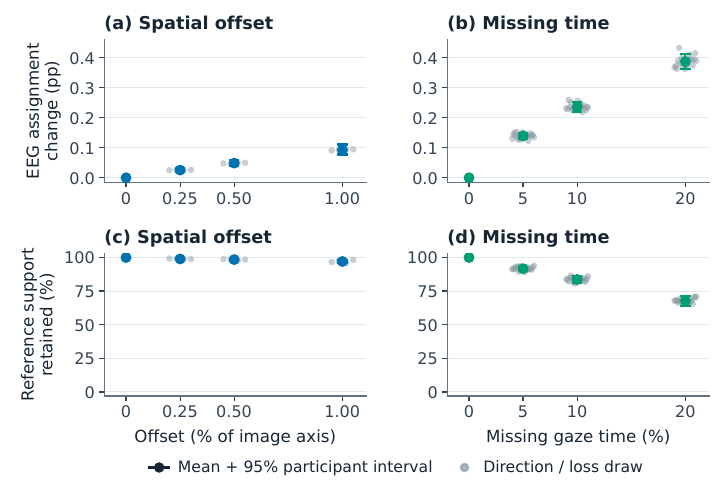}
\caption{Gaze-linked EEG assignment sensitivity. Panels (a,b) show mean absolute change in assigned relative alpha, in percentage points, on shared supported products. Panels (c,d) show fixed-reference support retention with equal participant weights. EEG window values and the quality mask stay fixed. Main points average four directions or 20 loss draws; whiskers give 95\% paired participant percentile intervals from 2,000 resamples. Gray points show individual directions or loss draws. All 42 participants contribute some defined change in every condition.}
\label{fig:eeg}
\end{figure}

Table~\ref{tab:eeg} reports EEG drift and fixed-reference support retention. Figure~\ref{fig:eeg} places their changes on the same condition grid. At a 1\% offset, mean drift was 0.0930 percentage points and mean support retention was 97.04\%. At 20\% time loss, drift reached 0.3877 percentage points and retention fell to 67.87\%. The corresponding 95\% participant intervals were [0.36, 0.41] percentage points and [63.70, 71.62]\%.

\begin{table}[h!]
\centering
\caption{Sensitivity of EEG assignment and reference support to spatial
offsets and gaze time loss. Intervals are 95\% paired participant
percentile intervals. Drift measures absolute relative-alpha change
on shared support in percentage points (pp); retention uses equal
participant weights.}
\label{tab:eeg}
\small
\renewcommand{\arraystretch}{1.15}
\begin{tabular*}{\linewidth}{@{\extracolsep{\fill}}lrrcrc@{}}
\toprule
& & \multicolumn{2}{c}{\textbf{Drift (pp)}}
  & \multicolumn{2}{c}{\textbf{Retention (\%)}} \\
\cmidrule(lr){3-4}
\cmidrule(lr){5-6}
\textbf{Setting} & \textbf{Level}
& \textbf{Estimate} & \textbf{95\% CI}
& \textbf{Estimate} & \textbf{95\% CI} \\
\midrule
Spatial offset & 0.25\% & 0.03 & [0.02, 0.03]
                        & 98.95 & [98.37, 99.39] \\
               & 0.50\% & 0.05 & [0.04, 0.06]
                        & 98.47 & [97.72, 99.03] \\
               & 1.00\% & 0.09 & [0.08, 0.11]
                        & 97.04 & [96.06, 97.85] \\
\addlinespace
Time loss      &  5\%   & 0.14 & [0.13, 0.15]
                        & 91.71 & [90.05, 93.08] \\
               & 10\%   & 0.24 & [0.22, 0.25]
                        & 83.62 & [80.97, 85.89] \\
               & 20\%   & 0.39 & [0.36, 0.41]
                        & 67.87 & [63.70, 71.62] \\
\bottomrule
\end{tabular*}
\end{table}

The lower panels of Fig.~\ref{fig:eeg} show the amount of original evidence available to the upper-panel comparison. Mean support loss at 20\% missing time was 32.13\% under the planned participant weighting. The separately pooled entry ratio was 74.22\% retained, or an average of 1,104.45 entries out of 1,488 per loss draw. The difference from 67.87\% follows from the weighting: the primary result gives participants equal weight after page and condition averages, while the pooled ratio weights each reference product entry equally.

All 42 participants contributed some drift in every condition. At finer resolution, descriptive support counts show complete local support loss in 55, 132, and 317 of the 4,540 participant--page--draw cells at 5\%, 10\%, and 20\% missing time. The last count is 6.98\% of those repeated cells. Participant mean retention at 20\% loss ranged from 34.58\% to 88.94\%, with a median of 69.40\%.

The reference window diagnostics further describe the assigned evidence. The mean number of qualifying products per window was 3.82, and the mean largest-product gaze fraction was 48.38\%, under page and participant averages. The latter used windows with a defined fraction. These saved diagnostics show how multiple product assignments can share a fixed EEG window, and they support interpreting drift at the assignment level defined in Eq.~\ref{eq:assigned}.

\subsection{Reference eye-choice sensitivity}
Table~\ref{tab:eye-choice} gives the matched-subset eye comparison. Left-only processing changed group membership on five pages, while right-only processing changed it on three. Right-only processing replaced two of the three members on page 6, where mean participant TV was 9.02 on the $\times100$ scale. The common participant counts were 40, 40, 39, 40, 40, and 40.

\begin{table}[h!]
\centering
\caption{Sensitivity to eye selection on matched participant subsets.
Turnover measures changes in group top-three membership relative to
fused gaze. Mean total variation (TV) measures participant-level
attention profile change across all 25 categories. The matched fused
reference for page 3 is $\{1,2,20\}$.}
\label{tab:eye-choice}
\small
\renewcommand{\arraystretch}{1.15}
\begin{tabular*}{0.95\linewidth}{@{\extracolsep{\fill}}crrrrr@{}}
\toprule
& & \multicolumn{2}{c}{\textbf{Turnover (\%)}}
  & \multicolumn{2}{c}{\textbf{Mean TV} $\times 100$} \\
\cmidrule(lr){3-4}
\cmidrule(lr){5-6}
\textbf{Page} & $\boldsymbol{n}$
& \textbf{Left} & \textbf{Right}
& \textbf{Left} & \textbf{Right} \\
\midrule
1 & 40 & 33.33 &  0.00 & 5.96 & 6.56 \\
2 & 40 & 33.33 & 33.33 & 5.92 & 5.35 \\
3 & 39 & 33.33 & 33.33 & 4.85 & 5.71 \\
4 & 40 & 33.33 &  0.00 & 5.67 & 5.49 \\
5 & 40 & 33.33 &  0.00 & 6.04 & 4.59 \\
6 & 40 &  0.00 & 66.67 & 6.15 & 9.02 \\
\bottomrule
\end{tabular*}
\end{table}

The comparison used each page's fused reference from that same subset. On page 3, this reference was $\{1,2,20\}$; the full-sample main reference was $\{1,20,24\}$. The matched calculation therefore keeps the participant basis aligned across eye choices. Eye choice changes usable time and the resulting profile, so the table describes sensitivity to the complete processing choice. A lab should record its left-eye, right-eye, or combined-eye rule and check how that choice affects the final list. Each comparison retains its own matched sample and reference list.

\section{Discussion}
\label{sec:discussion}

\subsection{Principal findings and scientific contribution}

The central finding of this study is that relatively stable EEG values can coexist with substantial losses of supporting evidence and changes in product rankings. At 20\% missing gaze time, 36.67\% of evaluated top-three lists changed, while mean participant-weighted retention of reference EEG summaries fell to 67.87\%. These outcomes reveal two complementary dimensions of biometric reporting reliability: the stability of reported findings and the availability of evidence supporting them. Their joint assessment provides a more informative account of how measurement quality affects the conclusions drawn from multimodal retail data.

\subsection{Gaze quality and ranking stability}

Our findings extend established research on spatial uncertainty and region assignment~\cite{R02Orquin2016,R03Hessels2016} by examining how measurement changes affect ranked marketing reports. The distinction between continuous attention shares and discrete ranking decisions is particularly important. Products receiving similar amounts of attention may exchange positions following modest changes in gaze assignment.

Figure~\ref{fig:rank-context} illustrates this relationship through the third- and fourth-ranked products on page 3, whose reference attention shares differ by only 0.01515 percentage points. Their similar resampled membership frequencies provide further evidence of uncertainty near the ranking cutoff. For a marketing researcher planning a subsequent layout study, both products merit further consideration. Reporting attention shares alongside membership frequencies therefore gives researchers a richer basis for selecting products and interpreting comparative attention measures.

\subsection{EEG assignment stability and evidence retention}

The EEG results reveal a complementary mechanism of reporting sensitivity. At 20\% missing gaze time, the mean absolute change in relative alpha on shared support was 0.39 percentage points, whereas participant-weighted retention fell to 67.87\%. The corresponding pooled retention was 74.22\%, reflecting the different weighting of reference product entries. Figure~\ref{fig:eeg} and Table~\ref{tab:eeg} demonstrate why assignment change and evidence retention deserve joint consideration.

The fixed reporting requirements explain this pattern. Each product summary requires at least 2~s of unique supported gaze and three finite EEG windows, each receiving at least 50~ms of product viewing time. Partial gaze loss can remove a product summary when its remaining evidence falls below these requirements.

This finding extends recent work examining gaze-defined EEG epochs, multimodal prediction, and the information carried by feature construction~\cite{R09Kalaganis2025,R13Usman2025,R07Priyadharshini2026,R08Bulut2026}. In our reference analysis, each EEG window serves an average of 3.82 qualifying products, with the largest-product time fraction averaging 48.38\%. These observations, together with established research on overlapping neural responses and ocular activity~\cite{R14Dimigen2021,R15Ploechl2012}, support interpreting relative alpha as a descriptive signal measure associated with products through viewing time.

\subsection{Implications for marketing research and AI}

The findings suggest a practical approach to biometric reporting in which measurement quality and uncertainty accompany product-level outcomes. Marketing researchers can present attention shares, ranked membership, close alternatives near the ranking cutoff, and the viewing-time and window support associated with EEG summaries. The eye-selection results in Table~\ref{tab:eye-choice} further illustrate the importance of documenting processing choices: right-eye-only processing replaces two members of the matched top-three list on page 6.

Table~\ref{tab:worked-report} translates these findings into concrete reporting recommendations, connecting the attention and EEG outcomes in Tables~\ref{tab:attention} and~\ref{tab:eeg} to subsequent marketing decisions.

\begin{table}[h!]
\centering
\caption{Worked examples of biometric marketing reports.
Membership denotes inclusion frequency in resampled top-three lists.
The proposed applications reflect the scope of each result.}
\label{tab:worked-report}
\small
\setlength{\tabcolsep}{5pt}
\renewcommand{\arraystretch}{1.20}
\begin{tabularx}{\linewidth}{
    @{}
    >{\raggedright\arraybackslash}p{0.19\linewidth}
    >{\raggedright\arraybackslash}X
    >{\raggedright\arraybackslash}X
    @{}}
\toprule
\textbf{Scope} &
\textbf{Empirical evidence} &
\textbf{Reporting recommendation} \\
\midrule

\textbf{Reference}
\newline Page 3
\newline Attention
&
\textbf{Product 24:} 5.2778\% attention share; 44.15\% membership.
\newline
\textbf{Product 2:} 5.2626\% attention share; 46.35\% membership.
&
Consider both products for further evaluation in a subsequent
layout study, given their close attention shares and membership
uncertainty.
\\
\addlinespace[5pt]

\textbf{20\% time loss}
\newline Study-wide
\newline Attention
&
44 of 120 lists changed (36.67\%), with one product replaced
per changed list.
\newline
Mean turnover: 12.22\%.
&
Report the frequency of list changes alongside the proportion
of members replaced to characterize ranking sensitivity.
\\
\addlinespace[5pt]

\textbf{20\% time loss}
\newline Study-wide
\newline EEG
&
Assignment drift: 0.39 pp on shared support.
\newline
Participant-weighted retention: 67.87\%.
\newline
Pooled retention: 74.22\%.
&
Present changes in assigned EEG values alongside the retained
reference evidence, distinguishing participant-weighted and
pooled estimates.
\\

\bottomrule
\end{tabularx}
\end{table}

For AI applications, these measures provide additional information about input quality, ranking uncertainty, and evidence availability before downstream analysis. This approach advances transparency and systematic evaluation in marketing AI~\cite{R18RivasZhao2023,R19RivasZhao2026} and supports the careful interpretation of biometric measurements advocated in consumer neuroscience~\cite{R20Plassmann2015}. The same procedure offers a practical laboratory exercise in which students evaluate gaze quality, compare processing choices, and prepare evidence-based marketing reports using NeuMa recordings.

\subsection{Strengths, limitations, and future research}

A methodological strength of this study is its controlled evaluation of both modalities across 73 conditions, preserving EEG features, product regions, and reference eligibility. Paired participant resampling further accounts for participant-level uncertainty while preserving the relationship between attention and EEG measurements.

The findings characterize the sensitivity of reports for 42 participants, six fixed brochure pages, and the specified perturbation scenarios and support requirements. The recorded gaze provides a consistent reference, and the participant intervals quantify uncertainty conditional on these pages and conditions. Future research can extend this framework to additional retail layouts, naturally occurring tracking faults, combined perturbations, alternative EEG windows, channel selections, and support thresholds. Such extensions would help establish reporting practices across a wider range of biometric marketing and multimodal AI applications.

\section{Conclusion}
\label{sec:conclusion}
This study establishes eye-tracking quality as a critical factor in the reliability of multimodal retail marketing reports. Through 73 controlled conditions involving 42 participants and six retail brochure pages, we demonstrate how spatial offsets and missing gaze time affect both product rankings and gaze-linked EEG evidence. A spatial offset of 1\% produced 8.33\% mean top-three turnover across four directions. At 20\% missing gaze time, 44 of 120 evaluated product lists changed (36.67\%), yielding 12.22\% mean top-three turnover. Mean participant-weighted retention of reference EEG summaries fell to 67.87\%, while mean absolute assignment change among products with shared support was only 0.39 percentage points of relative alpha. Together, these findings establish numerical stability and evidence retention as complementary measures of reporting reliability.

Our findings provide a practical foundation for improving biometric reporting in marketing research and assessing multimodal data quality in AI applications. We recommend reporting product attention shares, ranking uncertainty, EEG assignment changes, and retained evidence as complementary outcomes. For marketing researchers, this approach supports informed product selection, comparative evaluation, and the design of subsequent consumer studies. For AI researchers, it provides a systematic approach to assessing measurement sensitivity and evidence availability before downstream analysis. Ultimately, this work advances a more transparent and evidence-driven approach to multimodal retail analytics, in which the reliability of reported findings becomes an explicit and measurable component of the analytical process.

\subsubsection{Data availability.}
The study uses the public NeuMa raw and processed version-4 releases, with DOIs \href{https://doi.org/10.6084/m9.figshare.22117001.v4}{\nolinkurl{10.6084/m9.figshare.22117001.v4}} and \href{https://doi.org/10.6084/m9.figshare.22117124.v4}{\nolinkurl{10.6084/m9.figshare.22117124.v4}}. The analysis follows the released participant identifiers and dataset documentation~\cite{R01Georgiadis2023}.

\begin{credits}
\subsubsection{Acknowledgments}
The authors thank the members of the Rivas.AI Lab (\url{https://lab.rivas.ai}) for their support and valuable feedback throughout the project.
\end{credits}

\bibliographystyle{splncs04}
\bibliography{references}
\end{document}